\documentclass[11pt]{article}
\usepackage[margin=1in]{geometry}
\usepackage{amsmath,amssymb,amsthm,bm}
\usepackage{booktabs}
\usepackage{graphicx}
\usepackage{float}
\usepackage[authoryear,round]{natbib}
\usepackage{enumitem}
\usepackage[colorlinks=true,linkcolor=blue,citecolor=blue,urlcolor=blue]{hyperref}

\newtheorem{theorem}{Theorem}

\newtheorem{remark}{Remark}
\theoremstyle{definition}

\newcommand{\R}{\mathbb{R}}
\newcommand{\E}{\mathbb{E}}
\newcommand{\N}{\mathcal{N}}

\newcommand{\dd}{\,\mathrm{d}}

\title{Softball Repulsive Priors:\\
Tractable Representation and Infinite Mixture}
\author{Leo Duan}
\date{}

\begin{document}
\maketitle

\begin{abstract}
Bayesian clustering allows an unbounded number of components a priori, and lets the posterior select a small finite number of clusters as occupied components. Repulsive mixture priors are an intuitive solution to counter over-clustering: using a repulsion kernel vanishing at zero distance between component locations, the posterior is tilted toward clustering at distinct locations. Despite many appealing properties, the strength of repulsion largely depends on hyperparameter specification and often requires post-hoc calibration to mitigate the sensitivity. In this article, we propose a new view of the repulsive prior: starting from an independent base prior, we condition on the event that no pair of locations falls within its random repulsion radius. Under this softball representation, the cumulative distribution function of the radius becomes the repulsion kernel. We show that many existing repulsion kernels can be recovered under a suitable choice of radius distribution. After relaxing the rigidity in the radius distribution, we let the radius scale with the component weight, so that the repulsion becomes cluster-size adaptive, and compatible with an infinitely exchangeable sequence. The posterior distribution of the softball repulsive mixture, including the one on the hyperparameters, can be estimated using simple Gibbs sampling without the need to handle an intractable constant. We illustrate the strength of the framework through simulation studies and an application to the Shapley supercluster.
\end{abstract}

\section{Introduction}
Mixture likelihoods are routinely used in clustering, taking the form of
\begin{equation}\label{eq:mixture-likelihood}
    \mathcal L(y_i \mid \pi, \theta) = \sum_{k=1}^K \pi_k \phi(y_i \mid \theta_k),
\end{equation}
independently and identically distributed for $i=1,\dots,n$, where $\pi$ are the mixing
weights, $\phi$ the component-specific density or mass function, and $\theta$ the
component-specific parameters. Each data point has a latent discrete label $z_i\in [K]$
associated with a conditional probability 
$P(z_i=k \mid \pi,\theta,y_i) = \pi_k \phi(y_i \mid \theta_k)/\sum_{j=1}^K \pi_j \phi(y_i \mid \theta_j)$,
which characterizes clustering. Abundant solutions have been proposed in the Bayesian
nonparametric literature~\citep{malsiner2016,fruhwirth2019,vanhavre2015,argiento2022}.
Since the number of components is often unknown, one may either assign a prior to the
number of components $K$~\citep{nobile2004,miller2018}, or fit an overfitted
mixture~\citep{ishwaran2002,rousseau2011} in which $K$ is an upper bound
$K>T$, and $T$ is the number of components with at least one data point assigned in
the latent representation; the redundant components then have $\pi_k$ decreasing to zero,
corresponding to empty components. Under a suitable choice
of prior on $K$ and $\pi$, it has been established that the posterior of the clustering,
including $K$, converges to the one under the ground truth as $n$
diverges~\citep{miller2018,ascolani2023}.

In practice, for finite $n$, performance is often unsatisfactory due to
over-clustering, where the posterior produces clusters that are not well separated and the
number of clusters is much higher than the level that is expected, when the ground truth
is known, or desired for the purpose of interpretation. The reasons for this suboptimal
performance are largely twofold: (i) the component distribution $\phi$ is misspecified,
forcing~\eqref{eq:mixture-likelihood} to compensate for the difference between the true
$\phi^*$ and $\phi$ by adding components~\citep{cai2021}; (ii) even under correct
specification, the convergence of $K$ to the ground truth is empirically slow.

Repulsive priors~\citep{petralia2012} provide an intuitive solution to the
over-clustering issue. Suppose that $\theta$ contains the location parameters
$\mu_1,\dots,\mu_K\in\R^d$. One may then assign a prior on $\mu$ taking the form of
\begin{equation}\label{eq:repulsive-prior}
    \pi_0(\mu\mid K, \rho) = c_{K,\rho} \prod_{k=1}^K g(\mu_k) \prod_{j<k} h[ \|\mu_j-\mu_k\| \mid \rho ],
\end{equation}
where $g$ is a canonical prior density such as the Gaussian density $\N(m,\tau^2I_d)$,
while $h$ is a repulsion kernel $h: \R_{\ge 0}\to [0,\infty)$ such that $h(t\mid \rho) \to 0$
as $t\to 0$ for some norm $\|\cdot\|$, with $\rho$ governing the vanishing rate; $c_{K,\rho}$ is a normalizing constant.
For examples of $h$, \citet{petralia2012} use $\exp\{-\rho_1\|x-y\|^{-\rho_2}\}$, with $\rho_1>0$
and $\rho_2$ a positive integer, \citet{quinlan2017} use $1-\exp\{-\|x-y\|^2/(2\rho^2)\}$
with $\|\cdot\|$ a Mahalanobis distance, \citet{petralia2012} also propose replacing the product
in~\eqref{eq:repulsive-prior} by the minimum of $h$ over pairs, and \citet{xie2020} raise the product
to the power $1/K$. In parallel to the class of repulsive priors, there is a sizeable body
of work developed on similar ideas, such as the Strauss process on the component
locations~\citep{strauss1975,lawson2002,beraha2022}, Mat\'ern repulsive
process~\citep{rao2017,sun2022}, determinantal point
process~\citep{xu2016,bianchini2020,song2025} and its
simulation~\citep{affandi2013,rezaei2019}, non-local priors on the component
separation~\citep{fuquene2019}, entropy regularization of the
partition~\citep{franzolini2023}, repulsion in distance-based
clustering~\citep{natarajan2023}, and high-dimensional extension~\citep{ghilotti2024}.

Among the vast extended literature, the repulsive prior framework \eqref{eq:repulsive-prior} has a unique appeal in its intuitiveness and
simplicity, which carries over to straightforward implementation and efficient posterior computation, such as via slice sampling \citep{petralia2012} or a blocked-collapsed Gibbs sampler \citep{xie2020}. On the other hand, limitations still exist and motivate this article.

The first is the lack of tractable prior distribution on the distance $\|\mu_j-\mu_k\|$ under \eqref{eq:repulsive-prior}, which leads to difficulties in specifying $\rho$ and $K$ a priori, and in understanding how well they could adapt to the data. Even though algorithms \citep{beraha2022,beraha2025} have been developed to handle intractable $c_{K,\rho}$ in the posterior computation, there is a lack of quantification on how the distribution of $\|\mu_j-\mu_k\|$, such as its prior moments, is impacted by $(\rho,K)$. Importantly, a large $K$ under \eqref{eq:repulsive-prior} is not completely innocuous as in the overfitted model with independent $\mu_j$ --- here, empty components without data allocation still impose repulsion against the rest. Therefore, there is a sensitivity issue in specifying $K$. In practice, one often has to tune $\rho$ and $K$ in a post-hoc fashion, or calibrate the prior against a pre-determined separation distance \citep{petralia2012}.

The second is a disconnect between \eqref{eq:repulsive-prior} and the large nonparametric Bayes literature built on infinite mixtures, where $K\to\infty$. The latter enjoys the famous urn scheme of the predictive distribution \citep{blackwell1973}, and is natural in scientific settings, such as species sampling models \citep{favaro2009bayesian} where there is always a non-zero probability of discovering a new species. Intuitively, separating the locations over the non-trivial probability region under $g$ becomes harder as $K$ increases; as we formally establish later, the probability of separation tends to zero under the existing forms of repulsive prior, hence an asymptotic incompatibility.

In this article, we propose to address both issues via a new construction of the repulsive prior. Instead of specifying the marginal repulsive prior directly, we start from an independent base prior, then transform the base by conditioning on the event that no pair of locations falls within its repulsion radius, which is a latent variable. We show that the existing repulsive priors are equivalent to the marginal prior integrating out the latent radii, under some rigid distributional form. Once such rigidity is removed, the aforementioned limitations can be easily overcome. We now explain the details of generalization and characterize the advantages.

\section{Softball representation of repulsive priors}
\subsection{Tractable prior through conditioning}
We adopt the notation introduced above, and focus on creating repulsion between $\mu_1,\ldots,\mu_K \in \mathbb{R}^d$. Consider a base prior
\begin{equation}
\label{eq:gen_prior}
\begin{aligned}
& \mu_k \stackrel{iid}\sim g(\cdot), \qquad 1\le k\le  K\\
& R	\sim f(\cdot \mid \rho), \quad R=\{r_{jk}>0: 1\le j<k\le K \}
\\
& \rho \sim  s(\cdot)
\end{aligned}
\end{equation}
where we use $g,f,s$ to denote both the distribution and the probability mass or density function, including all the normalizing constants, and $r_{jk}$ denotes the repulsion radius drawn independently of $\mu$, with $R$ the matrix form. We now condition on the event \(
E=\big\{(\mu,R,\rho):\|\mu_j-\mu_k\|>r_{jk}\ \text{for all } j<k\big\},
\) obtaining a conditioned joint prior:
\begin{equation}
\label{eq:softball}
\pi_0(\mu, R,\rho \mid E) = \frac{s(\rho)f(R \mid \rho) \prod_{k=1}^{K} g(\mu_k)  \prod_{j<k}1(\|\mu_j-\mu_k\|>r_{jk})}{P(E)},
\end{equation}
which we refer to as the softball representation: given $R$, each $\mu_j$ has a repulsion ball $B(\mu_j,r_j)$ with $r_j=\min_{k: k\neq j}r_{jk}$ and $r_{kj}=r_{jk}$ that is void of any other $\mu_k$; since $R$ is itself random, the repulsion effect is soft. To be general, $\|\cdot\|$ can be any norm, and includes the Euclidean norm as a special case.

One can then integrate over $R$ to obtain the repulsive prior on the locations and $\rho$:
\begin{equation}
\label{eq:marginal_softball}
\pi_0(\mu,\rho\mid E) = \frac{s(\rho) \prod_{k=1}^{K} g(\mu_k) P(E\mid \mu,\rho) }{P(E)}.
\end{equation}
In both \eqref{eq:softball} and \eqref{eq:marginal_softball}, $P(E)$ is a probability that may be intractable, but $P(E)$ does not need to be evaluated during the posterior estimation. 

For now, we want to make connection to the existing repulsive priors, by examining the $\rho$-dependent prior:
\begin{equation}
\label{eq:cond_softball}
\pi_0(\mu\mid E,\rho) = \frac{ \prod_{k=1}^{K} g(\mu_k) P(E\mid \mu,\rho)}{P(E\mid \rho)},
\end{equation}
which is due to $\pi_0(\mu\mid E,\rho)= \pi_0(\mu,\rho\mid E) /\pi_0(\rho\mid E)$ and $\pi_0(\rho\mid E)=s(\rho)P(E\mid\rho) /P(E)$. 

Consider two specific choices of $f(\cdot \mid \rho)$. First, suppose the $r_{jk}$ are independent and identically distributed, each with cumulative distribution function (CDF) $h:\mathbb R_+\to [0,1]$ indexed by $\rho$. Since the radii are independent of $\mu$, we have $P(E\mid\mu,\rho)=\prod_{j<k}h[\|\mu_j-\mu_k\|\mid\rho]$, and therefore
\[
\pi_0(\mu \mid E, \rho) = \frac{ \prod_{k=1}^{K} g(\mu_k)   \prod_{j<k} h[ \|\mu_j-\mu_k\| \mid \rho] }{P(E\mid \rho)},
\]
which is almost identical to \eqref{eq:repulsive-prior}, except that $h$ is now $[0,1]$-valued.
It is not hard to see that $\exp\{-\rho_1\|x-y\|^{-\rho_2}\}$ used by \citet{petralia2012} is the CDF of a Fr\'echet distribution with location $0$, while $1-\exp\{-\|x-y\|^2/(2\rho^2)\}$ used by \citet{quinlan2017} is the CDF of a Rayleigh with scale $\rho$. Second, suppose instead that all the radii share a common value, $r_{jk}=r_0>0$ for every pair, with $r_0$ having CDF $h$. Then $E$ holds if and only if $r_0$ falls below the smallest pairwise distance, so that $P(E\mid\mu,\rho)=P\big(r_0<\min_{j<k}\|\mu_j-\mu_k\|\bigm|\rho\big)$: the product over pairs is replaced by the minimum over pairs, which is the alternative form considered by \citet{petralia2012} and \citet{xie2020}. In both cases, the normalizing constant is $c_{K,\rho}=1/P(E\mid\rho)$, usually intractable.

 Therefore, the softball repulsion form \eqref{eq:softball} is a generalized framework that covers the existing repulsive priors, and is more convenient to handle than
the $\rho$-dependent form \eqref{eq:cond_softball}.

\subsection{Prior moments and specification}\label{subsec:prior}
One challenge the existing repulsive priors face is the difficulty in tuning $\rho$, which governs the repulsion effect on pairwise distances. The softball representation allows us to address this issue, since we can focus on the prior distribution of $r_{jk}$, a lower bound for the pairwise distance.

Typically, one is interested in quantifying the prior mean and variance. Since \eqref{eq:softball} is now tractable for numerical simulation, such as a Gibbs sampler that draws $\rho,\mu,R$ alternately from their full conditionals, we can estimate the moments numerically. On the other hand, the two moments are available analytically under some choices of prior and norm. We now illustrate one such case.

Consider the repulsion under
$\mu_k$ iid from $g=\N(m,\tau^2I_d)$ and $r_{jk}$ iid from $f(\cdot\mid \rho)=\text{Rayleigh}(\rho)$. Letting $D_{jk}:=\|\mu_j-\mu_k\|_2$, the Euclidean distance, we have $D_{jk}^2/(2\tau^2)$ marginally distributed as $\chi^2_d$. Omitting the subscript $jk$ and taking a single pair, so that $E=\{D>r\}$, we use the fact that
\[
\pi_0(r\mid\rho,E)=\frac{f(r\mid\rho)\,P(D>r)}{P(E\mid\rho)},
\]
where $P(E\mid\rho)=1-\beta$ with $\beta=(1+2\tau^{2}/\rho^{2})^{-d/2}$. At $d=2$, $P(D>r)=\exp\{-r^2/(4\tau^2)\}$ so we have $(r\mid \rho,E)$ a Rayleigh$(\rho_{\rm eff})$ with
$
1/{\rho_{\rm eff}^{2}}=1/{\rho^{2}}+1/{2\tau^{2}},
$
hence $\rho_{\rm eff}$ roughly equal to $\min (\rho,\sqrt2\,\tau)$ by the harmonic-mean property. For any $d$, we have closed-form expressions:
\begin{equation}
	\label{eq:r2cond}
\begin{aligned}
& \E(r\mid\rho,E)=\frac{1}{1-\beta}\Big\{\rho\sqrt{\tfrac{\pi}{2}}\;
I_{\frac{2\tau^{2}}{\rho^{2}+2\tau^{2}}}\Big(\tfrac12,\tfrac d2\Big)
-\frac{2\tau\,\Gamma\{(d+1)/2\}}{\Gamma(d/2)}\Big(1+\frac{2\tau^{2}}{\rho^{2}}\Big)^{-(d+1)/2}\Big\},\\
&\E(r^{2}\mid\rho,E)=\frac{2\rho^{2}}{1-\beta}\Big\{1-\beta-\frac{d\tau^{2}}{\rho^{2}}\Big(1+\frac{2\tau^{2}}{\rho^{2}}\Big)^{-(d+2)/2}\Big\},
\end{aligned}
\end{equation}
with $I_x(a,b)$ the regularized incomplete beta function. Both moments increase with $\rho$. We provide the derivation in the appendix.

\begin{figure}[H]
\centering
\includegraphics[width=0.86\textwidth]{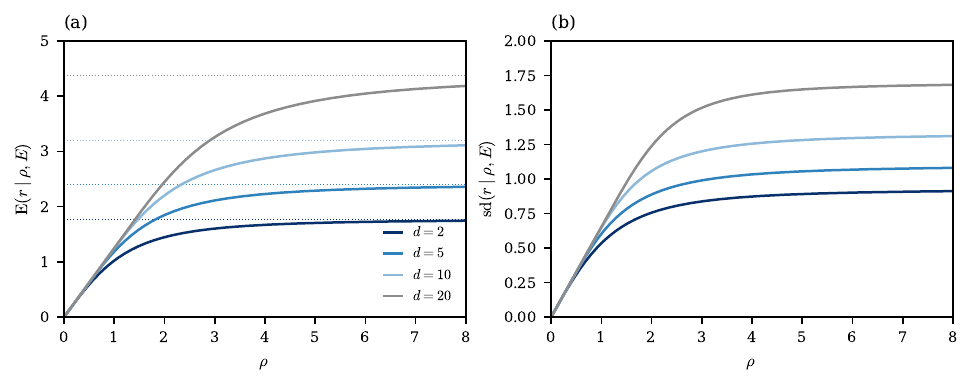}
\caption{The two moments of \eqref{eq:r2cond} as functions of $\rho$ at $\tau=1$, for $d=2,5,10,20$: (a) the conditional mean, with the large-$\rho$ upper bounds dotted, (b) the conditional standard deviation.}
\label{fig:moments}
\end{figure}

Interestingly, in contrast to a common belief that $\rho\to \infty$ leads to infinite separation between $\mu_j$ and $\mu_k$, the above two moments are upper bounded by their limits:
\begin{equation}\label{eq:ceiling}
\E(r\mid\rho,E)\;\longrightarrow\;\frac{4(d+1)}{3d}\frac{\Gamma\{(d+1)/2\}}{\Gamma(d/2)}\,\tau,
\qquad
\E(r^{2}\mid\rho,E)\;\longrightarrow\;(d+2)\,\tau^{2}.
\end{equation}
The ceiling itself does not rely on the base measure or on the choice of norm. For a Rayleigh radius, the conditional density of $r$ converges to $2\,r\,P(D>r)/\E(D^{2})$ whenever $\E(D^{2})<\infty$, so that $\E(r^{k}\mid\rho,E)\to2\,\E(D^{k+2})/\{(k+2)\E(D^{2})\}$ for any law of the pairwise distance $D$ with $\E(D^{k+2})<\infty$; the displayed values are this limit evaluated at $D^{2}=2\tau^{2}\chi^{2}_{d}$, which is the Gaussian base under the Euclidean norm. Figure~\ref{fig:moments} plots the two moments against $\rho$ at $\tau=1$.

To complete the prior specification, we hold the base prior fixed and let only the radius scale adapt to the data: with the data standardized, the base measure is centered at the origin and set to the scale of the data, $m=0$ and $\tau=1$ throughout, and $\rho^{2}\sim\text{Inverse-Gamma}(a_\rho,b_\rho)$, whose density vanishes as $\rho\to0$ and so keeps the repulsion in force. We use $a_\rho=2$, so $b_\rho$ is the prior mean of $\rho^{2}$.

The scale of $b_\rho$ is not free of the dimension. Two atoms drawn from the base measure lie about $\tau\sqrt{2d}$ apart. As a result, if $b_\rho$ were constant in $d$, the pairwise repulsion probability $\beta=(1+2\tau^{2}/\rho^{2})^{-d/2}$ would decay exponentially in $d$ a priori. Therefore, we set $b_\rho=\tau^{2}d$, so that the prior mean of $\rho^{2}$ grows with the dimension at the rate the squared distances do, and
$
\beta\to\;e^{-1}$ as $d\to 
\infty$.

\subsection{Adaptive softball with weight-dependent radius}\label{subsec:weight}
We now explore an extended parameterization under \eqref{eq:softball}, so that the repulsion effect can adapt to the data, allowing an infinite mixture. We first establish a negative result on existing priors: with the radii following a non-adaptive distribution, free of the component weights, the event $E$ becomes null as $K\to \infty$.

\begin{theorem}\label{thm:null}[Asymptotic failure of packing]
Let $\mu_1,\mu_2,\dots\stackrel{iid}\sim g$ for a probability measure $g$ on $\R^d$ without atoms, $g(\{x\})=0$ for every $x$, let the radii be independent of $\mu$ with common distribution function $h(\cdot\mid\rho)$, and write
\[
E_K=\big\{\|\mu_j-\mu_k\|>r_{jk}\ \text{for all } 1\le j<k\le K\big\},\qquad E_\infty=\bigcap_{K\ge 2}E_K .
\]
Assume the radii are positive with positive probability, that is $\lim_{\delta\downarrow0}h(\delta\mid\rho)<1$. Then $P(E_K\mid\rho)\downarrow P(E_\infty\mid\rho)$ with
\begin{enumerate}[leftmargin=*,label=(\roman*)]
\item $P(E_\infty\mid\rho)=0$, when the radii $r_{jk}$ are independent across pairs;
\item $P(E_\infty\mid\rho)=P(r_0=0)$, when all pairs share one radius $r_{jk}=r_0$, in which case, provided this probability is positive, the law of $\mu$ given $E_\infty$ is the unconditioned base prior and carries no repulsion.
\end{enumerate}
\end{theorem}

\begin{figure}[H]
\centering
\includegraphics[width=0.92\textwidth]{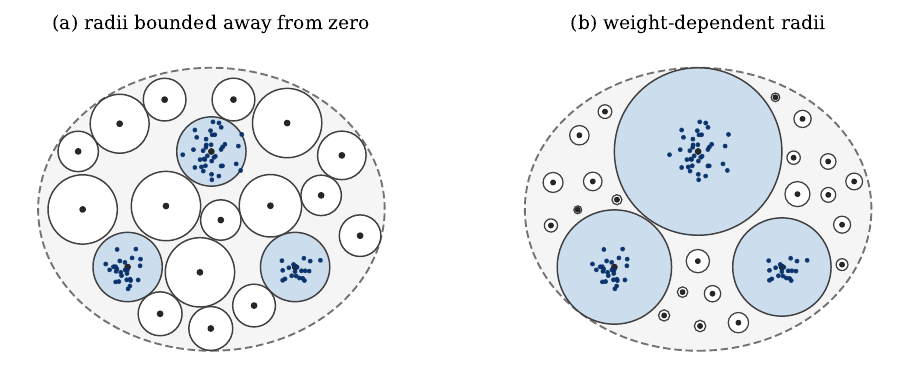}
\caption{Illustration of repulsion balls inside the high probability region of the base measure $g$. Data are shown as scattered deep blue points. Left: The existing repulsive priors have radii drawn from a common distribution, so the radius is effectively bounded away from zero.  Since empty components still create non-trivial repulsion effects (white balls without data), there are two consequences: (i) $K$ cannot grow indefinitely with $n$; (ii) $K$ would be forced to a small value if the repulsion strength is set too large.
 Right: Softball with weight-dependent radius solves both issues, since now empty components have radii shrunk to zero.}
\label{fig:pack}
\end{figure}

All proofs are given in Appendix~\ref{app:proofs}. Theorem~\ref{thm:null} suggests that the repulsion radii should be allowed to go to zero as the number of locations grows. However, this does not mean that {\em all} radii must go to zero --- one intuitive solution is letting the radius scale with the size of the cluster, that is the number of allocated data points, so that an empty component exerts almost no repulsion; see Figure~\ref{fig:pack}.

Practically, since the cluster size is not available a priori, we use the mixing weight $w$ instead. For simplicity, we adopt the Dirichlet process law for $w=(w_1,w_2,\ldots)$,
\[
v_k \stackrel{iid}\sim \mathrm{Beta}(1,\alpha),\qquad w_1=v_1,\qquad w_k=v_k\prod_{l<k}(1-v_l),\qquad k\ge 2,
\]
and combine it with~\eqref{eq:softball} using non-identical $r_{jk}$:
\begin{equation}\label{eq:wradius}
\begin{aligned}
	&\mu_k \stackrel{iid}\sim g(\cdot),\quad k\ge 1,\qquad \xi_{jk}\stackrel{iid}\sim f(\cdot\mid 1),\quad 1\le j<k<\infty,\\
& r_{jk}=\rho\,\xi_{jk}\,(w_jw_k)^{\kappa/d} 1(w_j\ge \epsilon, w_k\ge \epsilon),
\end{aligned}
\end{equation}
where $\epsilon\ge0$ is a fixed small constant, $\epsilon \ll \rho$. In theory, one could set $\epsilon=0$, hence the indicator is always one. In practice, however, a small $\epsilon>0$ is convenient computationally, as it bypasses dealing with infinitely many repulsion terms with $r_{jk}>0$ in the posterior.

Here we take $f(\cdot\mid\rho)$ as a scale family with scale $\rho>0$, and $\kappa>0$ is a fixed constant that governs the vanishing rate of repulsion as $w_j\to 0$; given $w$, the radius of a pair follows $f(\cdot\mid\rho_{jk})$ with CDF $h(\cdot\mid\rho_{jk})$ and scale $\rho_{jk}=\rho\,(w_jw_k)^{\kappa/d}$. Only the radii of pairs with small weights are forced toward zero, while a pair of locations both carrying non-trivial mass keeps a radius of order $\rho$. We use the $1/d$ power, so that the repulsion ball of a pair has volume proportional to $\rho^{d}(w_jw_k)^{\kappa}$; then $\kappa=1$ makes that volume proportional to the product of the two weights, with total $\rho^{d}\sum_{j<k}w_jw_k\le\rho^{d}/2$ regardless of the number of atoms; taking $\kappa<1$ shrinks the radii more slowly and keeps repulsion effective among smaller clusters. 

Conditioning the above base prior on the all-pairs event $E_\infty=\{\|\mu_j-\mu_k\|>r_{jk}$ for all $1\le j<k<\infty\}$, which depends on $w$ through the radii, we set
\[
G=\sum_{k\ge 1} w_k\,\delta_{\mu_k},\qquad \tilde\mu_i\mid G \stackrel{iid}\sim G,\qquad y_i\mid\tilde\mu_i\sim \phi(\cdot\mid\tilde\mu_i),\qquad i=1,\dots,n .
\]
We now show that the conditioning event has positive probability for every $\rho>0$.

\begin{theorem}\label{thm:positive}
Assume that $g$ has a density bounded by $\bar g<\infty$, that $\E(\xi^d)<\infty$, and that $\kappa>0$ is constant. Then, with $V_d$ the Lebesgue volume of the unit ball of $\|\cdot\|$, which is $\pi^{d/2}/\Gamma(d/2+1)$ for the Euclidean norm, and $\E$ taken under the law of $(w,\mu,\xi)$ before conditioning on $E_\infty$:
\begin{enumerate}
\item[(i)] if in addition $h(t\mid\rho')>0$ for every $t>0$ and $\rho'>0$, that is the radius law places mass arbitrarily close to zero, then $P(E_\infty)>0$ for every $\rho>0$;
\item[(ii)] the complement event $E_\infty^c$ admits the upper bound
\begin{equation}\label{eq:pbound}
P(E_\infty^c)\;\le\;\tfrac12\,\bar g\,V_d\,\E(\xi^d)\,C_{\alpha,\kappa}\,\rho^{d},
\qquad
C_{\alpha,\kappa}=\frac{\E(v^{2\kappa})}{\big\{1-(\alpha/(\alpha+2\kappa))^{1/2}\big\}^{2}}<\infty.
\end{equation}
\end{enumerate}
\end{theorem}

For simplicity, we refer to the construction \eqref{eq:wradius} conditioned on $E_\infty$ as the adaptive softball. To complete its prior specification, note that $w_jw_k<1$, so the repulsion effect diminishes quickly under a large $\kappa$; we therefore use a small $\kappa$. In all examples, we use $\kappa=0.1$. For the mixing weight, we use the Dirichlet process prior for the $w_j$. The concentration is fixed at $\alpha=0.5$ in our examples. Alternatively, one may assign a prior on $\alpha$, as suggested by \citet{ascolani2023}, so that over-clustering could be penalized via shrinking $\alpha$ as $n$ increases. However, in order to clearly show the effects of repulsion, we fix $\alpha$ in this article. We now further characterize the urn scheme under $(G\mid E_{\infty})$.

\subsection{Conditioned urn scheme under adaptive softball}
When \eqref{eq:mixture-likelihood} has $\theta_k=(\mu_k,\eta)$ with $\eta$ shared across components, an equivalent representation is $y_i\sim \phi(\cdot\mid \tilde\mu_i,\eta)$ and $\tilde\mu_i=\mu_k$ with probability $w_k$; that is, the $\mu_k$ are distinctly valued. Before conditioning, $\tilde\mu_1,\dots,\tilde\mu_n$ follow the Dirichlet process joint law, which we write as $\pi_0(\tilde\mu_1,\dots,\tilde\mu_n)$. Applying conditioning, we have
\begin{equation}\label{eq:tiltn}
\pi_0(\tilde\mu_1,\dots,\tilde\mu_n\mid E_\infty)=\pi_0(\tilde\mu_1,\dots,\tilde\mu_n)\,\frac{P(E_\infty\mid \tilde\mu_1,\dots,\tilde\mu_n)}{P(E_\infty)},
\end{equation}
where both sides are marginal laws, with $(w,\mu,\xi)$ integrated out, and the second factor is the only departure from the Dirichlet process. The denominator $P(E_\infty)=1-P(E^c_\infty)$ is the constant bounded in Theorem~\ref{thm:positive}.

Taking the ratio of~\eqref{eq:tiltn} at $n+1$ and at $n$ gives the urn scheme,
\begin{equation}\label{eq:predictive}
\begin{aligned}
& \pi_0(\tilde\mu_{n+1}=\mu_j \mid \tilde\mu_1,\dots,\tilde\mu_n,E_\infty) = \frac{n_j\,\psi_n(\mu_j)}{\alpha+n},
\quad
\pi_0(\tilde\mu_{n+1}\in \dd\tilde\mu \mid \tilde\mu_1,\dots,\tilde\mu_n,E_\infty) = \frac{\alpha\,\psi_n(\tilde\mu)\,g(\dd\tilde\mu)}{\alpha+n},\\
&\psi_n(\tilde\mu)=\frac{P(E_\infty\mid \tilde\mu_1,\dots,\tilde\mu_n,\tilde\mu_{n+1}=\tilde\mu)}{P(E_\infty\mid \tilde\mu_1,\dots,\tilde\mu_n)} .
\end{aligned}
\end{equation}
Here $\mu_1,\dots,\mu_{T_n}$ are the distinct values among $\tilde\mu_1,\dots,\tilde\mu_n$ and $n_j=\#\{i\le n:\tilde\mu_i=\mu_j\}$ are their multiplicities. We see that $\psi_n\equiv1$ for all $\tilde\mu$ would recover the urn scheme of \citet{blackwell1973}.

Therefore, $\psi_n(\tilde\mu)$ carries the repulsion effect. Now, writing $\tilde\mu_{1:n}=(\tilde\mu_1,\dots,\tilde\mu_n)$, before conditioning $\tilde\mu_{n+1}$ follows the \citet{blackwell1973} urn, applying the tower property gives
\[
\begin{aligned}
P(E_\infty\mid\tilde\mu_{1:n})
&=\E\big\{P(E_\infty\mid\tilde\mu_{1:n},\tilde\mu_{n+1})\bigm|\tilde\mu_{1:n}\big\}\\
&=\frac{1}{\alpha+n}\Big\{\sum_{j=1}^{T_n}n_j\,P(E_\infty\mid\tilde\mu_{1:n},\tilde\mu_{n+1}=\mu_j)
+\alpha\int P(E_\infty\mid\tilde\mu_{1:n},\tilde\mu_{n+1}=\tilde\mu)\,g(\dd\tilde\mu)\Big\}.
\end{aligned}
\]
Dividing both sides by $P(E_\infty\mid\tilde\mu_{1:n})$ yields
\[
\mathbb E_{\tilde\mu}\psi_n(\tilde\mu)=1,
\]
where the expectation is taken under the unconditioned law of \citet{blackwell1973} urn scheme. Therefore, the interpretation of $\mathbb E_{\tilde\mu}\psi_n(\tilde\mu)=1$ is that some location $\tilde\mu$ will lead to $\psi_n(\tilde\mu)\le 1$ and some $\psi_n(\tilde\mu)\ge 1$. Although it is tempting to think that having a new $\tilde\mu$ coincide with an earlier $\tilde\mu_i$ would make $E_{\infty}$ more likely, as it does not add a new repulsive point, the effect of repulsion grows with the cluster size, hence there is no guarantee that $\psi_n(\tilde\mu)>1$ in such a case.

Consider the case $\tilde\mu_{n+1}\in \dd\tilde\mu$: all locations are drawn before conditioning, so a new location has law $g$ tilted by the repulsion kernel $h$,
\begin{equation}\label{eq:newatom}
\psi_n(\tilde\mu)\,g(\dd\tilde\mu)\;\propto\; g(\dd\tilde\mu)\,\E\Big[\prod_{j\ge1} h\big(\|\tilde\mu-\mu_j\| \bigm| \rho\,(w_\star w_j)^{\kappa/d}\big)\Bigm| \tilde\mu_1,\dots,\tilde\mu_n,E_{\infty}'\Big],
\end{equation}
where $\mu_\star$ is the atom that the $(n+1)$th observation is allocated to, an atom of $G$ that is already present and that no earlier observation used, and $w_\star$ is its weight, so that no mass is added to $\sum_k w_k=1$; the product runs over every other atom, those of weight below $\epsilon$ contributing a factor one, $E_{\infty}'$ is the conditioning event restricted to the pairs that do not involve the new atom, and $\mathbb E$ is taken over $w_\star$, over the weights $w_j$ and over the locations of the unoccupied atoms, under the law given the first $n+1$ allocations, which does not depend on $\tilde\mu$. Further, integrating out the locations leaves the law of the partition of $\{1,\dots,n\}$, which depends on block sizes $n_1,\dots,n_k$ with $\sum_j n_j=n$; therefore, applying conditioning gives an exchangeable partition probability function (EPPF):
\begin{equation}\label{eq:eppf}
p_n(n_1,\dots,n_k)=\frac{\alpha^{k}\prod_{j=1}^{k}(n_j-1)!}{(\alpha)_n}\;\frac{q_n(n_1,\dots,n_k)}{{P(E_\infty)}},
\end{equation}
where
\(
q_n(n_1,\dots,n_k):=P(E_\infty\mid \text{the partition has block sizes } n_1,\dots,n_k),
\) and $(u)_t=\Gamma(u+t)/\Gamma(u)$ for $u,t>0$, so that $(\alpha)_n=\alpha(\alpha+1)\cdots(\alpha+n-1)$.

In general, the factor $q_n$ is an expectation of an infinite product and is not available in closed form. Nevertheless, for specific choices of $g$ and $f$, and for small $\rho$, the ratio $q_{n+1}/q_n$ admits a relatively simple expression, which illustrates the effect of repulsion in the predictive scheme.
\begin{theorem}\label{thm:urn}
Let $g=\N(m,\tau^2I_d)$, let $f(\cdot\mid\rho)=\text{Rayleigh}(\rho)$. Put
\[
\gamma_n=\frac{1}{(n+\alpha+1)_{2\kappa}\,(2\tau^{2})^{d/2}},\qquad
B_n(\epsilon)=\sum_{l=1}^{k}(n_l)_\kappa+\alpha\Big\{\Gamma(\kappa)-\frac{\epsilon^{\kappa}}{\kappa}\,(n+\alpha+1+\kappa)_\kappa\Big\}.
\]
The $(n+1)$th observation joins one of the $k$ occupied blocks or opens a new one, with
\[
\begin{aligned}
&\pi_0\big(\tilde\mu_{n+1}=\mu_j \bigm| \tilde\mu_1,\dots,\tilde\mu_n,E_\infty\big)=
\frac{W_{n,j}}{\sum_{l=1}^{k}W_{n,l}+W_{n,0}},\\
&\pi_0\big(\tilde\mu_{n+1}\notin\{\mu_1,\dots,\mu_k\} \bigm| \tilde\mu_1,\dots,\tilde\mu_n,E_\infty\big)=
\frac{W_{n,0}}{\sum_{l=1}^{k}W_{n,l}+W_{n,0}},
\end{aligned}
\]
where
\[
\begin{cases}
W_{n,j}=n_j-\rho^{d}\gamma_n\,\kappa\,(n_j)_\kappa\big\{B_n(\epsilon)-(n_j)_\kappa\big\}+R_n, & \tilde\mu_{n+1}=\mu_j,\\[1.5ex]
W_{n,0}=\alpha\big\{1-\rho^{d}\gamma_n\,\Gamma(1+\kappa)\,B_n(\epsilon)\big\}+R_n, & \tilde\mu_{n+1}\notin\{\mu_1,\dots,\mu_k\},
\end{cases}
\]
with a remainder $R_n=O\big(\rho^{2d}+\rho^{d+2}+\epsilon^{\kappa+1\wedge\alpha}\log(1/\epsilon)\big)$ common to the $k+1$ weights.
\end{theorem}

\begin{remark}
For comparison, in the same unnormalized form, the Pitman--Yor process prior \citep{pitman1997}, with existing-cluster discount $\varsigma\in[0,1)$ and concentration $\vartheta>-\varsigma$, has
$
W_{n,j}=n_j-\varsigma,\; W_{n,0}=\vartheta+\varsigma k,
$
and the normalized generalized gamma process \citep{lijoi2007controlling}, with existing-cluster discount $\varsigma\in(0,1)$ and scale $\lambda>0$, has
$
W_{n,j}=(n_j-\varsigma)\,{\mathcal V_{n+1,k}}/{\mathcal V_{n,k}},\; W_{n,0}={\mathcal V_{n+1,k+1}}/{\mathcal V_{n,k}},
$
where $\mathcal V_{n,k}$
is based on the upper incomplete gamma function. Theorem \ref{thm:urn} differs in that $W_{n,0}$ here does not receive a positive boost from the discount on $W_{n,j}$, but instead receives another discount $-\alpha\rho^{d}\gamma_n\,\Gamma(1+\kappa)\,B_n(\epsilon)$. Roughly speaking, since $\alpha$ is small relative to $n_j$, as $\rho>0$ increases the discount is more prominent on $W_{n,0}$, hence penalizing the formation of a new cluster, as illustrated in the simulation below.
\end{remark}

\begin{figure}[H]
\centering
\includegraphics[width=0.55\textwidth]{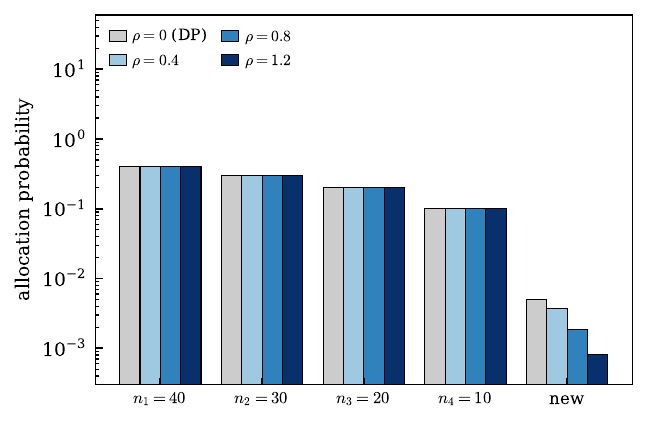}
\caption{Allocation probability of the $(n+1)$th observation to one of four existing blocks, of sizes $(40,30,20,10)$, or to a new block, as $\rho$ grows.  Repulsion cuts the probability of creating a new block from $5.0\times10^{-3}$ to $1.9\times10^{-3}$ at $\rho=0.8$ and to $8.2\times10^{-4}$ at $\rho=1.2$.}
\label{fig:urn}
\end{figure}

Figure~\ref{fig:urn} shows the marginal allocation probability of the $(n+1)$th observation given a partition of the first $n=100$ into blocks of sizes $(40,30,20,10)$, as $\rho$ grows. The probability is calculated with $g$ and $f$ as in Theorem \ref{thm:urn} with $\alpha=0.5$, $\kappa=0.1$, $d=2$, $\tau=1$ and the locations integrated out.

\subsection{Posterior computation}\label{sec:computation}
We now describe a Gibbs sampling algorithm for the infinite mixture model described above. For a finite mixture model at fixed $K$, one can replace the update step for $v_k$ by one for $w_k$, typically via a finite Dirichlet update subject to the same pair constraints.

We use $z_i$ for the allocation of $y_i$, $D_{jk}=\|\mu_j-\mu_k\|$, and use the slice variables $u_i$ of \citet{walker2007} to avoid handling the infinite dimension of $(\mu,w)$. The augmented target is
\begin{equation}\label{eq:target}
\begin{aligned}
\Pi(w,\mu,\xi,\rho,z,u\mid y)\propto\;& s(\rho)\prod_{k\ge1}g(\mu_k)\prod_{k\ge1}\mathrm{Beta}(v_k;1,\alpha)
\prod_{i=1}^{n}1(u_i<w_{z_i})\,\phi(y_i\mid\mu_{z_i})\\
&\times\prod_{j<k}f(\xi_{jk}\mid1)\,
1\big\{\rho\,\xi_{jk}\,(w_jw_k)^{\kappa/d} 1(w_j\ge \epsilon,w_k\ge\epsilon)<D_{jk}\big\} .
\end{aligned}
\end{equation}
Taking $\epsilon>0$ makes the last product finite. The slice variables truncate the mixture at random: with $u_*=\min_i u_i$, $z_i$ can only be allocated to the atoms with $w_k>u_*$. Growing the stick until the unused mass falls below $u_*\wedge\epsilon$, that is taking
\[
K^*=\min\Big\{K:\;\sum_{k\le K}w_k>1-u_*\wedge\epsilon\Big\},
\]
instantiates every atom that can receive an observation and every atom that can carry a radius at once. The remaining atoms have $w_k<\epsilon$, so their indicators in \eqref{eq:target} are identically one and they drop out of the conditioning, while they also lie below $u_*$ and so receive no data. The constraints therefore run over the finite set
$
\mathcal{P}=\{(j,k):\;j<k\le K^*,\;w_j\ge\epsilon,\;w_k\ge\epsilon\},
$
and each step below is an exact full conditional of \eqref{eq:target}.

A Gibbs sweep cycles through the following.
\begin{enumerate}[leftmargin=*,label=(\alph*)]
\item $u_i\mid\cdot\sim\mathrm{Unif}(0,w_{z_i})$, after which $K^*$ is recomputed and the stick $v$ extended until the unused mass falls below $u_*\wedge\epsilon$; each new atom is drawn from $g$ subject to whichever constraints of $\mathcal{P}$ it enters, with fresh $\xi_{jk}$ for its pairs.
\item $P(z_i=k\mid\cdot)\propto\phi(y_i\mid\mu_k)\,1(w_k>u_i)$, a discrete draw over $k\le K^*$.
\item $\mu_k\mid\cdot\propto g(\mu_k)\prod_{i:z_i=k}\phi(y_i\mid\mu_k)\,\prod_{l:(k,l)\in\mathcal{P}}1\{\|\mu_k-\mu_l\|>r_{kl}\}$, the conditional restricted to the complement of the balls $B(\mu_l,r_{kl})$ over the constrained pairs, using rejection or slice sampling.
\item $v_k\mid\cdot\sim\mathrm{Beta}(1+n_k,\;\alpha+\sum_{l>k}n_l)$ restricted by the pair constraints $w_jw_m<\{D_{jm}/(\rho\,\xi_{jm})\}^{d/\kappa}$ for $(j,m)\in\mathcal{P}$, drawn by rejection sampling for each $v_k$.
\item $(\rho,\xi)\mid\cdot$ in one block. Hold the radii $r_{jk}=\rho\,\xi_{jk}(w_jw_k)^{\kappa/d}$ fixed, draw \[
\rho^{2}\mid\mu,R,w\;\sim\;\mathrm{Inverse\text{-}Gamma}\big(a_\rho+|\mathcal{P}|,\;\;b_\rho+\tfrac12 S_r\big),
\]
where $S_r=\sum_{(j,k)\in\mathcal{P}}r_{jk}^{2}(w_jw_k)^{-2\kappa/d}.$
The radii then follow at the new scale, $\xi_{jk}\mid\cdot\sim f(\cdot\mid1)$ truncated to $\big(0,\;D_{jk}/\{\rho(w_jw_k)^{\kappa/d}\}\big)$ for $(j,k)\in\mathcal{P}$ and $\xi_{jk}\mid\cdot\sim f(\cdot\mid1)$ otherwise.
\end{enumerate}

We focus on relatively low-dimensional settings, and find that the above algorithm enjoys good mixing performance. We provide the source code in Rust. For higher-dimensional settings, one could replace steps (c)--(d) with a blocked update, such as a Hamiltonian Monte Carlo step.

\section{Numerical studies}

\subsection{Simulation}\label{sec:illus}
We generate $n=300$ observations in $d=2$ from a three-component Gaussian mixture with weights $(0.4,0.35,0.25)$ and a common standard deviation $\sigma$, set so that the centers lie about $\Delta$ standard deviations apart, with $\Delta\in \{3,5,7\}$. We standardize the data and fit the infinite Gaussian mixture model with the adaptive softball prior, using a Rayleigh radius and the Euclidean distance. We compare the performance against two alternatives: a Dirichlet process mixture without repulsion, and an overfitted mixture with $K=30$ components, weights $\mathrm{Dirichlet}(\alpha/K,\dots,\alpha/K)$ and non-adaptive radii on all $K(K-1)/2$ pairs. All hyperparameters are specified as described above. In each setting, we run the Markov chain for $150{,}000$ iterations, discard the first $50{,}000$ as burn-in and thin by ten. We report $\Delta=5$ here, $\Delta=3$ and $\Delta=7$ in Appendix~\ref{app:delta}. Figure~\ref{fig:mcmc} shows good mixing under the adaptive softball at $\Delta=5$.

\begin{figure}[H]
\centering
\begin{minipage}{0.49\textwidth}
\centering
\includegraphics[width=\textwidth]{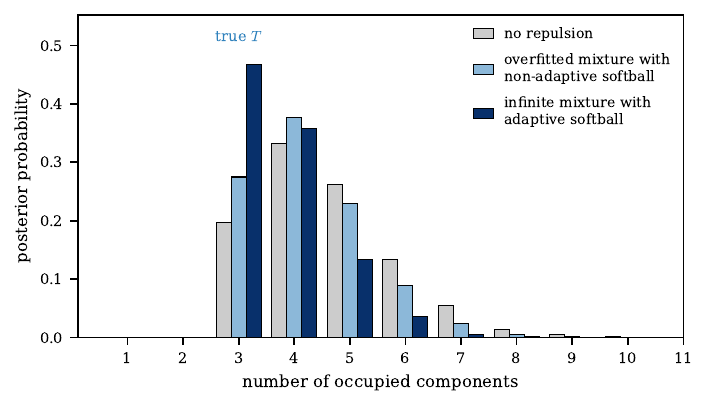}\\
(a) three components, $n=300$, $\Delta=5$
\end{minipage}
\hfill
\begin{minipage}{0.49\textwidth}
\centering
\includegraphics[width=\textwidth]{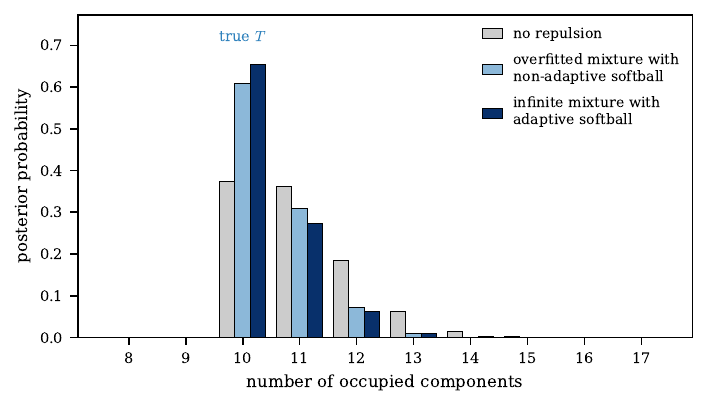}\\
(b) ten components, $n=1000$
\end{minipage}
\caption{Posterior of the number of occupied components $T$ in $d=2$, under the Dirichlet process mixture without repulsion, under an overfitted mixture with $K=30$ components and the non-adaptive softball, and under the infinite mixture with the adaptive softball. Both panels use the same three priors and the same hyperparameters.}
\label{fig:K}
\end{figure}

In Figure~\ref{fig:K}(a) we compare the posterior of the number of occupied components under the three priors on the same data at $\Delta=5$. Writing $T$ for the number of occupied components, the Dirichlet process mixture does worst, with $P(T=3\mid y)=0.20$ against the true value of three and $\E(T\mid y)=4.6$. The overfitted mixture with the non-adaptive softball does better, at $0.28$ and $4.2$. The adaptive softball does best, at $0.47$ and $3.8$, and it is the only one of the three whose posterior is modal at the truth. 

\begin{figure}[H]
\centering
\includegraphics[width=0.92\textwidth]{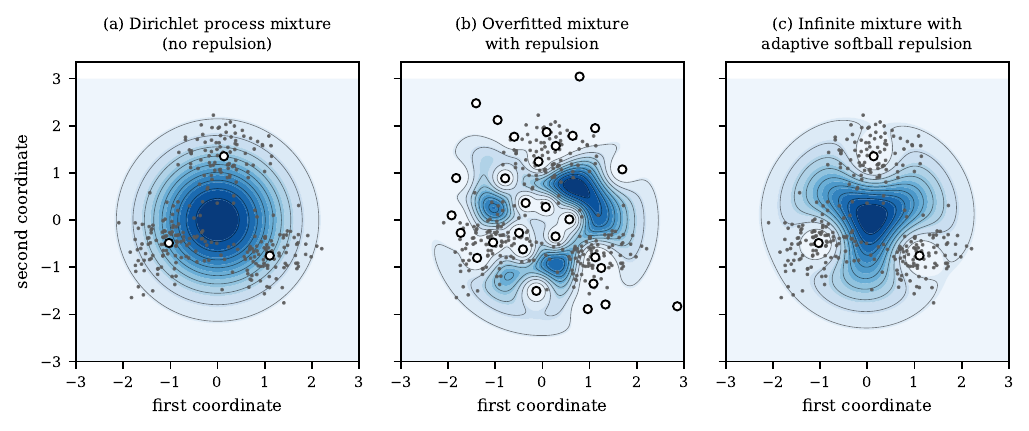}
\caption{Conditional density of a further location, with the data in gray and the locations conditioned on marked by circles. (a) the Dirichlet process mixture, where no location carries repulsion and the further one is unconstrained. (b) the overfitted mixture with $K=30$ components and the non-adaptive softball, conditioning on the other $29$ locations. (c) the infinite mixture with the adaptive softball, conditioning on the three occupied locations.}
\label{fig:contour}
\end{figure}

The posterior radius scale $\rho$ explains the gap between the two repulsive priors, which carry the same hyperparameters: we have $\rho=0.32$ under the non-adaptive softball, where all $\binom{K}{2}=435$ pairs have repulsion, against $0.81$ under the adaptive softball. Figure~\ref{fig:contour} shows where a further location may be placed under each prior. Under the adaptive softball only the occupied atoms carry radii, so a fourth atom sees three low-density regions carved out of the Gaussian base, at a radius scale of $0.61$. Under the non-adaptive softball all $K=30$ locations repel one another, whether or not they hold data, and the conditional for one of them given the other $29$ has a radius scale of $0.33$.

\begin{figure}[H]
\centering
\includegraphics[width=0.86\textwidth]{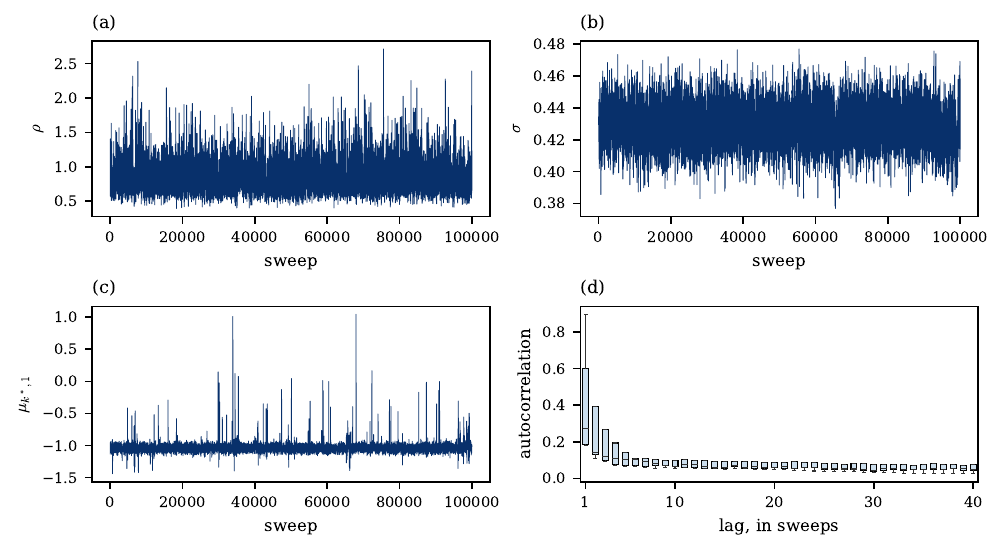}
\caption{Mixing of the Gibbs sampler under the adaptive softball. (a)--(c) traces of $\rho$, of $\sigma$, and of the first coordinate of the cluster mean. (d) autocorrelation at lags of $1$ to $40$, computed without thinning.}
\label{fig:mcmc}
\end{figure}

We repeat the comparison with ten components. The centers sit on a $5\times2$ lattice in $d=2$, the weights range from $0.06$ to $0.16$, the common standard deviation again leaves the nearest centers five standard deviations apart, and $n=1000$. Every hyperparameter is set as before. We show the result in Figure~\ref{fig:K}(b). The performance ranking is the same. Thanks to the larger sample size, all three are modal at the truth here, and they differ in how much mass they put on it: $0.38$ without repulsion, $0.61$ under the non-adaptive softball and $0.65$ under the adaptive softball, with $P(T\ge12\mid y)$ falling from $0.26$ to $0.08$ and $0.07$.

In addition, we show the result under other forms of distance in Appendix~\ref{app:norm}.

\subsection{Data application on the Shapley galaxies}\label{sec:shapley}

The Shapley galaxies is the densest concentration of galaxies in the nearby universe. We follow \citet{beraha2025}, and use the redshift survey of \citet{drinkwater2004} with $n=4206$ galaxies corresponding to recession velocity below $50{,}000$ km/s. We fit a Gaussian mixture model, using two of the priors compared in Section~\ref{sec:illus}: the Dirichlet process mixture, and the infinite mixture with the adaptive softball.

We use two different subsets of outcome variables separately. The first is the recession velocity alone, hence $d=1$, so that we can compare the result with the one reported by \citet{beraha2025}. The second is the position in space, hence $d=3$. The positions were computed from the two sky angles and the distance $V/H_{0}$, taking $H_{0}=70$ km/s/Mpc.
\begin{figure}[H]
\centering
\includegraphics[width=0.78\textwidth]{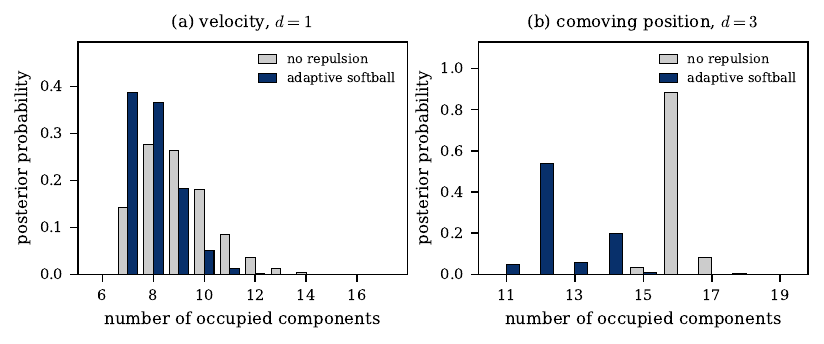}
\caption{Posterior of the number of occupied components for the Shapley supercluster, $n=4206$ galaxies, without repulsion and under the adaptive softball. (a) the recession velocity alone, each component carrying its own variance. (b) the comoving position, each component carrying its own covariance matrix.}
\label{fig:shapley}
\end{figure}

In this application, we let each component have its own variance or covariance parameter. At $d=1$ we assign prior $\sigma^{2}_{k}\sim\mathrm{Inverse\text{-}Gamma}(a_{\sigma},b_{\sigma})$ independently across $k$, with the same $(a_{\sigma},b_{\sigma})=(2,0.25)$ on the standardized scale. At $d=3$ we give each component a full covariance matrix, assigning prior $\Sigma_{k}\sim\mathrm{Inverse\text{-}Wishart}(\nu,\Psi)$ independently across $k$, with $\nu=d+2$ and $\Psi=b_{\sigma}(\nu-d-1)I_{d}$, so that $\E(\Sigma_{k})=b_{\sigma}I_{d}$, and we take the same $b_{\sigma}=0.25$. In both dimensions the repulsion acts on the locations alone. The other priors, as well as the Markov chain length and the thinning interval, are the same as in Section~\ref{sec:illus}. In addition, we empirically observe some sensitivity to the initialization of the Markov chain in the $d=3$ case. Therefore, we run every fit from five seeds and report the chain with the smallest $\E(T\mid y)$, out of a preference for model parsimony.

Figure~\ref{fig:shapley}(a) shows the posterior of the number of clusters at $d=1$. Without repulsion we obtain $\E(T\mid y)=9.0$, a posterior mode of eight, and a $95\%$ credible interval of $[7,12]$. Under the adaptive softball the three summaries become $7.9$, seven, and $[7,10]$, at a posterior radius scale of $0.46$ on the standardized scale, or $3{,}500$ km/s. Our result agrees with the one in \citet{beraha2025}.

\begin{figure}[H]
\centering
\includegraphics[width=0.7\textwidth]{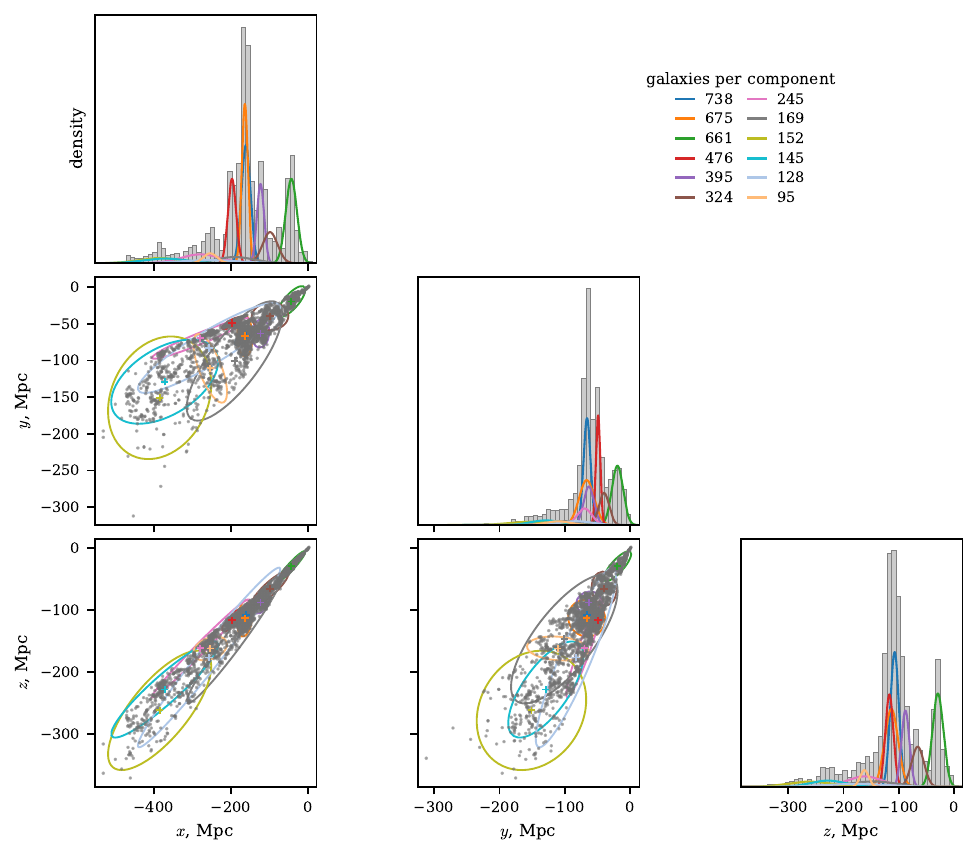}
\caption{Pairs plot of the comoving positions of the Shapley galaxies, in gray, with the twelve components of one posterior draw under the adaptive softball at $d=3$. The key gives the number of galaxies each component holds.}
\label{fig:shapley3}
\end{figure}

Figure~\ref{fig:shapley}(b) shows the posterior for position at $d=3$. Without repulsion we obtain $\E(T\mid y)=16.1$, a posterior mode of sixteen and a $95\%$ interval of $[15,17]$. Under the adaptive softball these become $12.1$, twelve and $[10,14]$, at a posterior radius scale of $34$ Mpc against a within-component standard deviation of $23$ Mpc. Figure~\ref{fig:shapley3} shows where those twelve components lie in $d=3$. The components hold between $95$ and $738$ galaxies. The survey is a cone with the observer at the origin, and the ellipses stretch along the line of sight.

\begin{figure}[H]
\centering
\includegraphics[width=0.7\textwidth]{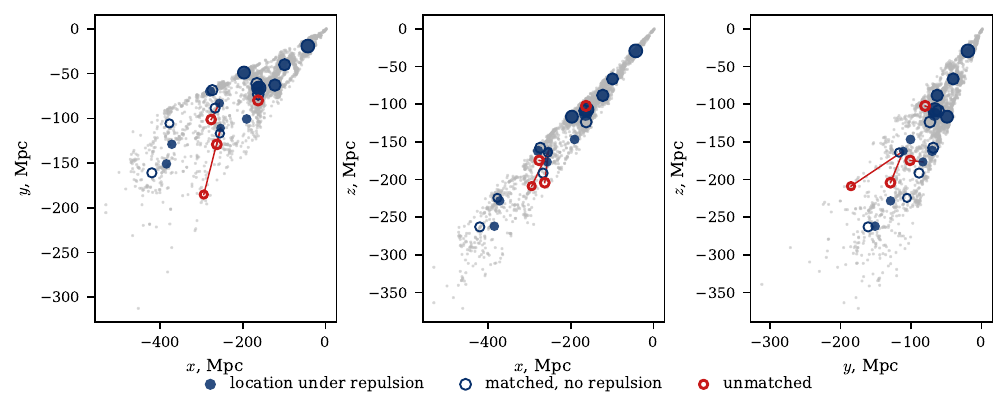}
\caption{Component locations at $d=3$ in the three coordinate planes, from one posterior draw of each fit at its own posterior mode of $T$: twelve locations under the adaptive softball, filled, and sixteen without repulsion, open circles. The open circles are blue when matched to a location under repulsion and red when unmatched, each red one joined by a line to the nearest location under repulsion.}
\label{fig:shapley3b}
\end{figure}

Figure~\ref{fig:shapley3b} compares the locations of the two fits side by side, taking from each chain one draw at its own modal $T$. Matching every location under repulsion to a distinct location of the fit without repulsion, by the assignment that minimizes the total squared distance, leaves four locations of the latter unmatched. The unmatched ones correspond to small components, holding $121$, $102$, $88$ and $27$ galaxies, and sitting $15$, $47$, $27$ and $97$ Mpc from the nearest location under repulsion.

\section{Discussion}
Having non-trivial distances between the cluster locations is often a reasonable. In this article we remove the need to tune the strength of the repulsion and the number of components, and learn both from the data instead. Several directions are worth pursuing beyond the scope of this article. First, on large-sample theory, repulsion under the adaptive softball could improve the posterior concentration rate for the mixing measure, which is closely related to \citet{ascolani2026} for the Dirichlet process mixture. Such a result should be available under suitable conditions on the base measure and on the radius distribution, yet, how general those conditions can be made need a careful exploration and scrutiny. Second, the choice of norm hence distance, appear to have little effect in the low-dimensional settings (as shown in Appendix~\ref{app:norm}), yet it may have a significant effect in high dimension, such as when clustering matrix- or tensor-valued data. Lastly, the conditioned joint prior strategy could serve purposes other than repulsion, such as encoding a similarity or covariate-dependent score between two locations, and it would likely retain its tractability.

\medskip
\noindent\textbf{Acknowledgment:} The author would like to thank David Dunson and Antonio Lijoi for their lectures presented at the International Society for Bayesian Analysis World Meetings (2022, 2026), and for the discussions over the years. The author is partially supported by the U.S. National Science Foundation grant DMS-2319551.

\medskip
\noindent\textbf{Disclosure of AI Assistance:} We used Claude Code 5.6 for code writing and for polishing the manuscript. We take full responsibility for the content of the article.

\section*{Appendix}

\appendix
\section{Proofs}\label{app:proofs}

\subsection*{Moments of the conditioned radius}
Let $g=\N(m,\tau^2I_d)$, let $f(\cdot\mid\rho)$ be Rayleigh with scale $\rho$, and let $D=\|\mu_j-\mu_k\|$ for one pair, so that $D^{2}=2\tau^{2}\chi^{2}_{d}$. Since $P(r>D\mid D)=\exp\{-D^{2}/(2\rho^{2})\}$, the moment generating function of $\chi^2_d$ gives $P(E^{c}\mid\rho)=\E e^{-D^{2}/(2\rho^{2})}=\beta$ with $\beta=(1+2\tau^{2}/\rho^{2})^{-d/2}$, and the displayed conditional in Section~\ref{subsec:prior} follows from $\pi_0(r\mid\rho,E)\propto f(r\mid\rho)P(D>r)$. At $d=2$, $P(D>r)=e^{-r^{2}/(4\tau^{2})}$, so the tilted density is proportional to $r\exp[-\tfrac{r^2}{2}\{\rho^{-2}+(2\tau^{2})^{-1}\}]$, a Rayleigh with scale $\rho_{\rm eff}$ satisfying $\rho_{\rm eff}^{-2}=\rho^{-2}+(2\tau^{2})^{-1}$.

For the moments, integrate first over $r$ at fixed $D$:
\[
\int_0^{D}r\,f(r\mid\rho)\,\mathrm dr=\rho\sqrt{\tfrac\pi2}\,\mathrm{erf}\Big(\frac{D}{\sqrt2\rho}\Big)-D\,e^{-D^{2}/(2\rho^{2})},\qquad
\int_0^{D}r^{2}f(r\mid\rho)\,\mathrm dr=2\rho^{2}\big\{1-(1+a)e^{-a}\big\},
\]
with $a=D^{2}/(2\rho^{2})$, and then over $D$. Writing $Z\sim\N(0,1)$ independent of $D$, $\mathrm{erf}(D/\sqrt2\rho)=P(\rho|Z|<D\mid D)$, and $\rho^{2}Z^{2}<D^{2}$ is the event $B<2\tau^{2}/(\rho^{2}+2\tau^{2})$ for $B=Z^{2}/(Z^{2}+\chi^{2}_{d})\sim\mathrm{Beta}(1/2,d/2)$, whence $\E\,\mathrm{erf}(D/\sqrt2\rho)=I_{2\tau^{2}/(\rho^{2}+2\tau^{2})}(1/2,d/2)$. The chi moment $\E D e^{-D^{2}/(2\rho^{2})}=2\tau\Gamma\{(d+1)/2\}\Gamma(d/2)^{-1}(1+2\tau^{2}/\rho^{2})^{-(d+1)/2}$ and the derivative identity $\E\,a e^{-a}=(d\tau^{2}/\rho^{2})(1+2\tau^{2}/\rho^{2})^{-(d+2)/2}$ give the two expressions in \eqref{eq:r2cond} after dividing by $P(E\mid\rho)=1-\beta$.

For the ceiling \eqref{eq:ceiling}, return to the conditional density. Since $\pi_0(r\mid\rho,E)\propto f(r\mid\rho)P(D>r)$ and $f(r\mid\rho)=\rho^{-2}r\,e^{-r^{2}/(2\rho^{2})}$, the factor $\rho^{-2}$ cancels in the normalization and $e^{-r^{2}/(2\rho^{2})}\to1$ uniformly on compacts as $\rho\to\infty$, while $P(D>r)$ has all moments; dominated convergence then gives
\[
\pi_0(r\mid\rho,E)\;\longrightarrow\;\frac{2\,r\,P(D>r)}{\E(D^{2})},
\]
the normalizer being $\int_0^\infty r\,P(D>r)\,\mathrm dr=\E(D^{2})/2$. The same identity at a general power, $\int_0^\infty r^{k+1}P(D>r)\,\mathrm dr=\E(D^{k+2})/(k+2)$, yields $\E(r^{k}\mid\rho,E)\to2\E(D^{k+2})/\{(k+2)\E(D^{2})\}$. With $D^{2}=2\tau^{2}\chi^{2}_{d}$ we have $\E D^{2}=2d\tau^{2}$, $\E D^{3}=8\tau^{3}\Gamma\{(d+3)/2\}/\Gamma(d/2)$ and $\E D^{4}=4d(d+2)\tau^{4}$, which give the two limits in \eqref{eq:ceiling}.

Monotonicity in $\rho$ comes from the same conditional density, written as
\[
\pi_0(r\mid\rho,E)\propto r\,e^{-r^{2}/(2\rho^{2})}P(D>r),
\]
a one parameter exponential family in the statistic $r^{2}$, with natural parameter $\theta=-1/(2\rho^{2})$ and carrier $r\,P(D>r)$, which requires only $\E D^{2}<\infty$. For $\rho_1<\rho_2$ the likelihood ratio $\exp\{(\theta_2-\theta_1)r^{2}\}$ is increasing in $r$, since $\theta$ increases with $\rho$, so the family is ordered by likelihood ratio and hence stochastically: $\E\{h(r)\mid\rho,E\}$ is nondecreasing in $\rho$ for every nondecreasing $h$. Differentiating the normalization gives $\partial\E\{h(r)\}/\partial\theta=\mathrm{cov}\{h(r),r^{2}\}$ and $\partial\theta/\partial\rho=\rho^{-3}$, so
\[
\frac{\partial}{\partial\rho}\E(r\mid\rho,E)=\frac{\mathrm{cov}(r,r^{2}\mid\rho,E)}{\rho^{3}}>0,
\qquad
\frac{\partial}{\partial\rho}\E(r^{2}\mid\rho,E)=\frac{\mathrm{var}(r^{2}\mid\rho,E)}{\rho^{3}}>0,
\]
the covariance being positive because $r$ and $r^{2}$ are strictly increasing functions of the same non-degenerate variable.

\subsection*{Proofs of the theorems}
\begin{proof}[Proof of Theorem~\ref{thm:null}]
Since $\{r>0\}=\bigcup_{\delta>0}\{r>\delta\}$, the assumption provides a $\delta>0$ with $p=P(r_{jk}>\delta)>0$. Cover $\R^d$ by countably many balls of diameter $\delta$; because $g$ is a probability measure, at least one such ball $C$ has $q=g(C)>0$. Let $m_K=\#\{k\le K:\mu_k\in C\}$, which is binomial with parameters $(K,q)$ and tends to infinity almost surely as $K\to\infty$. Any two locations in $C$ lie at distance at most $\delta$, so on $E_K$ no pair with both locations in $C$ has a radius exceeding $\delta$.

In case~(i) the radii are independent of $\mu$ and of one another, with $P(E_K\mid \mu,\rho)\le(1-p)^{\binom{m_K}{2}}$; taking expectations and applying dominated convergence gives $P(E_K\mid\rho)\to0$. In case~(ii) fix $t>0$ and repeat the construction with a ball $C_t$ of diameter at most $t$ and $g(C_t)>0$, which exists for the same reason. Two locations in $C_t$ are within $t$, so $E_K$ fails as soon as $C_t$ contains two of $\mu_1,\dots,\mu_K$, giving $P(E_K\mid r_0=t)\le P(m_K\le 1)\to 0$. Integrating over the law of $r_0$ leaves only the atom at the origin: the locations are almost surely distinct because $g$ has no atoms, so $P(E_\infty\mid r_0=0)=1$ and $P(E_\infty\mid\rho)=P(r_0=0)$. 
\end{proof}

\begin{proof}[Proof of Theorem~\ref{thm:positive}]
Let $N=\#\{(j,k): j<k,\ \|\mu_j-\mu_k\|\le r_{jk}\}$ count the violated pairs, so that $E_\infty^c=\{N\ge1\}$ and $P(E_\infty^c)\le \E(N)$ by Markov's inequality. The difference $\mu_j-\mu_k$ has density $y\mapsto\int g(x)g(x-y)\dd x$, bounded by $\bar g$, whence $P(\|\mu_j-\mu_k\|\le t)\le \bar g V_d t^d$ for every $t>0$, the unit ball of any norm being bounded with balls of radius $t$ having volume $V_dt^{d}$. The radii are independent of $\mu$, so conditioning on $w$ and on $\xi_{jk}$ and then averaging gives
\[
P\big(\|\mu_j-\mu_k\|\le r_{jk}\bigm| w\big)\;\le\;\bar g\,V_d\,\rho^{d}\,\E(\xi^{d})\,(w_jw_k)^{\kappa} ,
\]
where $P$ is taken under the law of $(\mu,\xi)$ before conditioning on $E_\infty$.
Summing over pairs,
\[
\E(N\mid w)\;\le\;\bar g\,V_d\,\rho^{d}\,\E(\xi^{d})\sum_{j<k}(w_jw_k)^{\kappa}
\;\le\;\tfrac12\,\bar g\,V_d\,\rho^{d}\,\E(\xi^{d})\,S^{2},
\qquad S=\sum_{k\ge1}w_k^{\kappa} .
\]
It remains to bound $\E(S^2)$. Stick-breaking gives $w_k=v_k\prod_{l<k}(1-v_l)$ with the $v_l$ independent, so
\[
\E(w_k^{2\kappa})=\E(v^{2\kappa})\,\big\{\E(1-v)^{2\kappa}\big\}^{k-1}=\E(v^{2\kappa})\Big(\frac{\alpha}{\alpha+2\kappa}\Big)^{k-1},
\]
because $\E(1-v)^{2\kappa}=\alpha/(\alpha+2\kappa)$ for $v\sim\mathrm{Beta}(1,\alpha)$. The ratio is strictly below one for every $\kappa>0$, and by the Cauchy--Schwarz inequality
\[
\E(S^{2})=\sum_{j,k}\E(w_j^{\kappa}w_k^{\kappa})\le\Big\{\sum_{k\ge1}\E(w_k^{2\kappa})^{1/2}\Big\}^{2}
=\frac{\E(v^{2\kappa})}{\big\{1-(\alpha/(\alpha+2\kappa))^{1/2}\big\}^{2}}=C_{\alpha,\kappa}<\infty .
\]
Taking expectations in the bound for $\E(N\mid w)$ yields~\eqref{eq:pbound}, whose right-hand side tends to zero as $\rho\to0$, proving (ii).

For (i), the radii are independent across pairs given $w$, so integrating the $\xi_{jk}$ out leaves, for almost every $\mu$, each distance being almost surely a continuity point of the radius law, the product
\[
P(E_\infty\mid w,\mu)=\prod_{j<k}h\big(\|\mu_j-\mu_k\|\bigm|\rho(w_jw_k)^{\kappa/d}\big),
\]
a product of factors in $[0,1]$, each strictly positive almost surely because $\|\mu_j-\mu_k\|>0$ almost surely. Such a product is positive precisely when $\sum_{j<k}\{1-h(\|\mu_j-\mu_k\|\mid\rho(w_jw_k)^{\kappa/d})\}<\infty$, the finitely many factors below $1/2$ contributing a finite amount and the remaining ones being controlled by $\log(1-x)\ge-2x$ for $x\le1/2$. That sum is exactly $\E(N\mid w,\mu)$, and the display above shows $\E(N)\le\frac12\bar gV_d\E(\xi^d)C_{\alpha,\kappa}\rho^d<\infty$ for every $\rho>0$. A nonnegative random variable with finite mean is finite almost surely, so the sum converges and $P(E_\infty\mid w,\mu)>0$ almost surely, whence $P(E_\infty)=\E\{P(E_\infty\mid w,\mu)\}>0$.
\end{proof}

\begin{proof}[Proof of Theorem~\ref{thm:urn}]
Let $N$ count the violated pairs. Bonferroni's inequalities give $q_n=1-\E(N\mid n_1,\dots,n_k)+O(\rho^{2d})$, the remainder being at most $\tfrac12\E\{N(N-1)\mid n_1,\dots,n_k\}$; bounding two pairs at a time as in the proof of Theorem~\ref{thm:positive}, with $\E(S^{4})<\infty$ in place of $\E(S^{2})$ for $S=\sum_{k\ge1}w_k^{\kappa}$, shows that this is of order $\rho^{2d}$. For Rayleigh radii of scale $\rho(w_jw_l)^{\kappa/d}$ and a Gaussian base, $\mu_j-\mu_l\sim\N(0,2\tau^2I_d)$ gives the violation probability of a pair exactly,
\[
\E\exp\Big\{-\frac{\|\mu_j-\mu_l\|^{2}}{2\rho^{2}(w_jw_l)^{2\kappa/d}}\Big\}
=\Big\{1+\frac{2\tau^{2}}{\rho^{2}(w_jw_l)^{2\kappa/d}}\Big\}^{-d/2}
=\Big(\frac{\rho^{2}}{2\tau^{2}}\Big)^{d/2}(w_jw_l)^{\kappa}+O(\rho^{d+2}),
\]
the relative error of the last step being $O(\rho^{2})$ and its sum over pairs again finite.
Given the partition, the Dirichlet process posterior splits the mass among the $k$ occupied blocks and the base measure according to $\mathrm{Dir}(n_1,\dots,n_k,\alpha)$; write $(p_1,\dots,p_k,p_0)$ for those masses, the unoccupied atoms carrying weights $p_0\tilde w_m$ for an independent stick-breaking sequence $\tilde w$. Dirichlet moments, together with the identity
\[
\E\Big(\sum_{m\ge1}\tilde w_m^{\kappa}\Big)(\alpha)_\kappa=\alpha\,\Gamma(\kappa),
\]
then give, in the case $\epsilon=0$,
\[
\E(N\mid n_1,\dots,n_k)=\frac{\rho^{d}}{(n+\alpha)_{2\kappa}\,(2\tau^{2})^{d/2}}
\Big[\sum_{j<l}(n_j)_\kappa(n_l)_\kappa+\alpha\Gamma(\kappa)\sum_{j}(n_j)_\kappa+\sigma_2\,(\alpha)_{2\kappa}\Big],
\]
with $\sigma_2=\E\{\sum_{m<m'}(\tilde w_m\tilde w_{m'})^{\kappa}\}<\infty$. A floor $\epsilon>0$ deletes the pairs with a weight below it. An occupied block is lost only on the event $\{p_l<\epsilon\}$, of probability $O(\epsilon^{n_l})$. For the unoccupied atoms, whose weights are $p_0\tilde w_m$, the small-weight behavior $\E\{\sum_m\tilde w_m^{\kappa}1(\tilde w_m<\delta)\}=\alpha\delta^{\kappa}/\kappa+O(\delta^{\kappa+1})$ applies with $\delta=\epsilon/p_0$, and the factor $p_0^{\kappa}$ cancels against $\delta^{\kappa}$, leaving
\[
\E\Big\{p_0^{\kappa}\sum_{m\ge1}\tilde w_m^{\kappa}1(p_0\tilde w_m<\epsilon)\Big\}=\frac{\alpha}{\kappa}\,\epsilon^{\kappa}+O\big(\epsilon^{\kappa+1\wedge\alpha}\log(1/\epsilon)\big),
\]
free of the partition. The remainder is not $O(\epsilon^{\kappa+1})$ here: the next term of the expansion is $p_0^{\kappa}O\{(\epsilon/p_0)^{\kappa+1}\}$, whose expectation is of order $\epsilon^{\kappa+1}\E\{p_0^{-1}1(p_0>\epsilon)\}$, and $p_0\sim\mathrm{Beta}(\alpha,m)$ at sample size $m$ makes this $\epsilon^{\kappa+\alpha}$ when $\alpha<1$ and $\epsilon^{\kappa+1}\log(1/\epsilon)$ when $\alpha=1$; the event $\{p_0\le\epsilon\}$, of probability $O(\epsilon^{\alpha})$, contributes at the same order. At sample size $m$, dividing by $(m+\alpha)_{2\kappa}$ and multiplying by the remaining Dirichlet moment $(n_j)_\kappa/(m+\alpha)_\kappa$ turns the leading term into $\alpha\epsilon^{\kappa}(m+\alpha+\kappa)_\kappa/\kappa$, since $(m+\alpha)_{2\kappa}/(m+\alpha)_\kappa=(m+\alpha+\kappa)_\kappa$; the ratio below uses it at $m=n+1$, which is the term subtracted in $B_n(\epsilon)$. A new block is opened with weight of order $(n+\alpha)^{-1}$ and so clears the floor up to $O(\epsilon^{\kappa+1})$, leaving $\Gamma(1+\kappa)$ unchanged. Joining block $j$ replaces $(n_j)_\kappa$ by $(n_j+1)_\kappa=(n_j)_\kappa(n_j+\kappa)/n_j$ and leaves the remaining factors alone, while opening a new block appends $(1)_\kappa=\Gamma(1+\kappa)$. In either case $q_{n+1}/q_n$ equals one plus a term that does not depend on the branch, minus $\rho^{d}\gamma_n\,\delta$ with
\[
\delta=\frac{\kappa}{n_j}(n_j)_\kappa\big\{B_n(\epsilon)-(n_j)_\kappa\big\}
\quad\text{or}\quad
\delta=\Gamma(1+\kappa)B_n(\epsilon) ,
\]
respectively. Multiplying by $n_j/(\alpha+n)$ and $\alpha/(\alpha+n)$ gives the $k+1$ weights in the statement, each carrying the error of the Bonferroni step, that of the pair expansion and that of the floor, of orders $\rho^{2d}$, $\rho^{d+2}$ and $\epsilon^{\kappa+1\wedge\alpha}\log(1/\epsilon)$; dividing by their sum removes the branch-independent factor and normalizes.
\end{proof}

\section{Simulation at other separations}\label{app:delta}
We repeat the three-component design of Section~\ref{sec:illus} at $\Delta=3$ and $\Delta=7$. The labels and the noise are held at those of the $\Delta=5$ data and only the centers are rescaled, so the designs differ in separation alone; the three priors, the hyperparameters and the chain lengths are unchanged.

\begin{figure}[H]
\centering
\includegraphics[width=\textwidth]{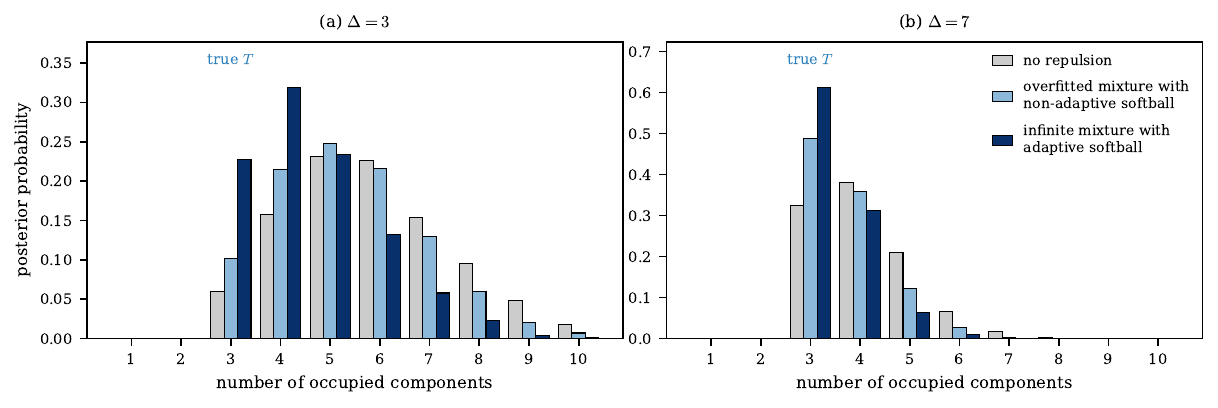}
\caption{Posterior of the number of occupied components for the three-component design at $\Delta=3$ and $\Delta=7$, under the same three priors and hyperparameters as Figure~\ref{fig:K}.}
\label{fig:Kdelta}
\end{figure}

Figure~\ref{fig:Kdelta} and Table~\ref{tab:delta} report the posterior of the number of occupied components $T$. The ordering of the three priors is the same at every separation, and every entry improves with $\Delta$: under the adaptive softball $P(T=3\mid y)$ rises from $0.23$ at $\Delta=3$ to $0.47$ and $0.61$, and $\E(T\mid y)$ falls from $4.6$ to $3.8$ and $3.5$, the mode reaching the truth from $\Delta=5$ on. The adaptive radius scale grows slowly with the separation, at $0.75$, $0.81$ and $0.85$, while the non-adaptive one stays at $0.33$, $0.32$ and $0.33$. The noise standard deviation is recovered at $0.31$ against a true $0.31$ at $\Delta=7$, against $0.60$ for a true $0.62$ at $\Delta=3$, where the extra components split the clusters. Mixing improves at the same time, the effective sample size for $\sigma$ rising from $234$ at $\Delta=3$ to $1{,}610$ and $6{,}760$.

\begin{table}[H]
\centering
\caption{Posterior of the number of occupied components at three separations, as $P(T=3)$ and $\E T$, both under the posterior given $y$, with the true value $T=3$. The $\Delta=5$ column repeats Section~\ref{sec:illus}.}
\label{tab:delta}
\small
\begin{tabular}{lcccccc}
\toprule
& \multicolumn{2}{c}{$\Delta=3$} & \multicolumn{2}{c}{$\Delta=5$} & \multicolumn{2}{c}{$\Delta=7$}\\
\cmidrule(lr){2-3}\cmidrule(lr){4-5}\cmidrule(lr){6-7}
& $P(T=3)$ & $\E T$ & $P(T=3)$ & $\E T$ & $P(T=3)$ & $\E T$\\
\midrule
no repulsion & $0.06$ & $5.9$ & $0.20$ & $4.6$ & $0.32$ & $4.1$\\
non-adaptive softball & $0.10$ & $5.4$ & $0.28$ & $4.2$ & $0.49$ & $3.7$\\
adaptive softball & $0.23$ & $4.6$ & $0.47$ & $3.8$ & $0.61$ & $3.5$\\
\bottomrule
\end{tabular}
\end{table}

\section{Alternative distances}\label{app:norm}
\begin{figure}[H]
\centering
\includegraphics[width=\textwidth]{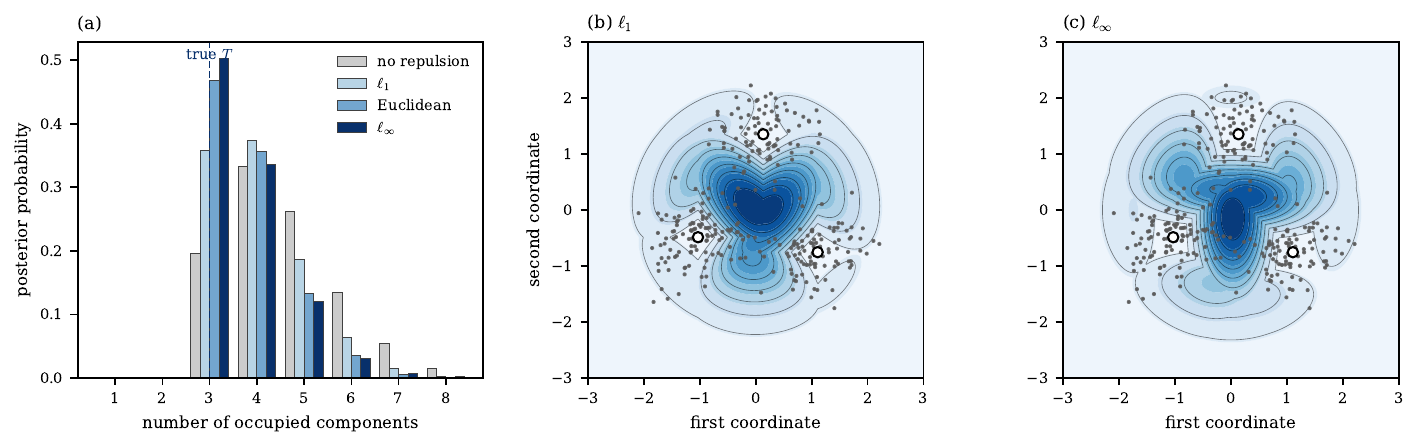}
\caption{Repulsion under alternative norms, for the three-component design at $\Delta=5$. (a) posterior of the number of occupied components, without repulsion and under the adaptive softball with the $\ell_1$, Euclidean and $\ell_\infty$ norms. (b), (c) conditional density of a further location given the three occupied ones, under $\ell_1$ and under $\ell_\infty$.}
\label{fig:l1}
\end{figure}

 The event $E_\infty$ is defined through a norm on $\R^d$, and the two structural results carry over: Theorem~\ref{thm:null} uses only a countable cover by sets of small diameter, and the bound in Theorem~\ref{thm:positive} depends on the norm only through $V_d$, the volume of its unit ball. We repeat the three-component design at $\Delta=5$ with $\|\cdot\|_1$ and with $\|\cdot\|_\infty$ in place of $\|\cdot\|_2$, holding the data, the base measure, the hyperparameters and the chain length fixed.
Figure~\ref{fig:l1}(a) compares the posterior of $T$. All three norms recover the truth far better than the Dirichlet process mixture, which gives $P(T=3\mid y)=0.20$ and $\E(T\mid y)=4.6$. They differ in strength in the order of their unit-ball volumes, which are $2$, $\pi$ and $4$ in $d=2$: under $\ell_1$ we obtain $0.36$ and $4.0$, under the Euclidean norm $0.47$ and $3.8$, and under $\ell_\infty$ $0.50$ and $3.7$. At a common $\rho$ a ball of larger volume excludes more, and the learned radius scale moves the other way only slightly, from $0.84$ to $0.81$ and $0.80$. The noise standard deviation is $0.43$ in all three fits. Figure~\ref{fig:l1}(b) and (c) show the conditional density for a fourth atom: the low density regions are the diamonds and the squares of the two unit balls, in place of the disks of Figure~\ref{fig:contour}(b).

\bibliographystyle{plainnat}
\bibliography{references}
\end{document}